\documentclass[11pt,a4paper]{article}
\usepackage{amsmath}
\usepackage{graphicx}
\usepackage[margin=2.2cm]{geometry}
\usepackage{setspace}

\begin{document}

\title{Diffusion effects on the phase diagram of a three-state immune-system
cellular automaton}
\author{{\normalsize Roberto da Silva$^{1}$, Pietra Sperb Atkinson$^{1}$, T\^ania
Tom\'e$^{2}$,} \\
{\normalsize J. Roberto Drugowich de Fel\'icio$^{3}$, and M\'ario J. de
Oliveira$^{2}$}\\
{\small $^{1}$Instituto de F\'isica, Universidade Federal do Rio Grande do
Sul,}\\
{\small Porto Alegre, RS, Brazil}\\
{\small $^{2}$Instituto de F\'isica, Universidade de S\~ao Paulo, S\~ao
Paulo, SP, Brazil}\\
{\small $^{3}$Departamento de F\'isica, Faculdade de Filosofia, Ci\^encias e
Letras de Ribeir\~ao Preto,}\\
{\small Universidade de S\~ao Paulo, Ribeir\~ao Preto, SP, Brazil}}
\date{}
\maketitle

\begin{abstract}
We investigate how local cell diffusion changes the phase diagram of the
three-state probabilistic cellular automaton of Tom\'e and Drugowich de
Fel\'icio [Phys. Rev. E \textbf{53}, 3976--3981 (1996)], inspired by the
T-helper-cell models of Brass and collaborators. Synchronous differentiation
and replacement updates are followed by random nearest-neighbor exchanges
with probability $\alpha$. Nonequilibrium Monte Carlo simulations on a
square lattice are analyzed through the relaxation of the ensemble-averaged
magnetization. For each differentiation probability $p$, we estimate the
critical replacement probability $r$ by maximizing the coefficient of
determination of a log--log fit, following the strategy developed for spin
models by da Silva et al. [Phys. Rev. E \textbf{85}, 066707 (2012)]. We
define the logarithmic fit-quality index $\mathcal{Q}=-\log_{10}(1-R^2)$ to
resolve differences between nearly optimal fits while preserving their
ranking. Along the regular portion of the diagram, the estimated critical
line shifts towards larger $r$ as diffusion increases. A single-site
mean-field calculation gives $r_c\simeq1.334\,p$, independent of diffusion
within the homogeneous closure, and provides a reference for comparison with
the published pair approximation and nondiffusive Monte Carlo results. At
zero diffusion, competing fit-quality peaks near $p=0.9$ reveal an ambiguity
in the optimization. These features motivate further dynamical
investigation, but do not by themselves establish multicriticality or a weak
first-order transition.
\end{abstract}

\section{Introduction}

The immune system is a natural setting for statistical-physics approaches
because its macroscopic responses emerge from interactions among many cells
and molecules. Reviews of immunology for physicists emphasize how stochastic
processes, collective behavior, and multiple interacting scales can be used
to organize this complexity~\cite{Perelson1997,Chakraborty2010,AltanBonnet2020}.
Within this perspective, a minimal lattice model provides a way to isolate
the consequences of local interactions and cell mobility.

The Th1--Th2 distinction was established through differences in cytokine
secretion and associated functions~\cite{Mosmann1989}. Mathematical models
of cytokine-mediated differentiation and cross-regulation illustrate how
feedback can shape the balance between these populations~\cite{Yates2000}.
The biological repertoire of differentiated CD4 T cells is broader than
this two-subset description~\cite{Zhu2010}. The present three-state
representation should therefore be understood as a deliberately reduced
model of population polarization, with Th0 representing the
undifferentiated state.

Local interactions between distinct T-helper-cell populations provide a
useful setting for studying collective ordering in stochastic biological
models. Brass, Grencis, and Else introduced a cellular automaton in which
competition between the two differentiated helper-cell subsets produces
population polarization under antigenic stimulation~\cite{BrassJTB1994}.
Brass and collaborators subsequently examined its dynamical and critical
behavior, relating the dominance of one subset to an ordering transition~%
\cite{BrassPRE1994}. These models translate a complex biological process
into local rules that can be investigated using methods of statistical
mechanics; their purpose is to identify collective mechanisms rather than
reproduce the full immunological response.

Tom\'e and Drugowich de Fel\'icio proposed a probabilistic three-state
version with independent control of differentiation and replacement
probabilities~\cite{Tome1996}. Their pair approximation and Monte Carlo
simulations identified a symmetry-breaking transition between a state with
balanced differentiated populations and a state dominated by one population.
Ortega, Pinheiro, Tom\'e, and Drugowich de Fel\'icio subsequently
investigated the phase diagram and critical behavior on square and cubic
lattices, finding results compatible with Ising universality~\cite%
{Ortega1998}. This connection is consistent with the general argument
linking continuous transitions in suitable irreversible models with up--down
symmetry to kinetic Ising behavior~\cite{Grinstein1985}. Symmetry alone,
however, does not locate the transition or establish its order throughout
parameter space.

A stochastic model can be defined directly by its transition probabilities,
without specifying a Hamiltonian or imposing detailed balance with respect
to a Gibbs distribution~\cite{Marro1999,Henkel2008,Henkel2010,Tome2000}. In this setting, phase
transitions are characterized through stationary order parameters,
correlations, and their dynamical scaling. The majority-vote model and
related irreversible spin models provide examples of continuous ordering
transitions with Ising critical behavior despite the absence of microscopic
reversibility~\cite{Oliveira1992,Oliveira1993}. These examples motivate the
comparison with equilibrium universality classes while leaving the
location of a transition dependent on the particular stochastic rules.

The transient dynamics offer a complementary route to criticality. Universal
behavior can emerge before a system reaches its stationary state~\cite%
{Janssen1989,Huse1989,Zheng2000}. Short-time Monte Carlo studies have
established practical routes to estimating critical parameters and exponents
from both ordered and disordered initial states~\cite{Schulke1996,Jaster1999,Moueddene2026}.
The use of mixed initial conditions also provides an estimator of the dynamic
exponent $z$~\cite{Silva2002}. For irreversible models, Tom\'e and de
Oliveira demonstrated short-time universality using order-parameter time
correlations~\cite{TomeOliveira1998}; the role of symmetry in this approach
was subsequently examined more generally by Tom\'e~\cite{Tome2003}.

For the same three-state automaton considered here, Tom\'e and Drugowich de
Fel\'icio studied the short-time evolution of the order parameter, its
moments, and the Binder cumulant, obtaining critical-exponent estimates
consistent with kinetic Ising universality~\cite{TomeDrugowich1998}.
Later, da Silva and Alves Jr. studied dynamic and global-persistence exponents using
nonequilibrium simulations~\cite{Silva2005}. A systematic procedure for
locating critical parameters from the quality of magnetization power laws
was developed by da Silva, Drugowich de Fel\'icio, and Martinez~\cite%
{Silva2012}, and subsequently applied to critical and Lifshitz points of the
axial-next-nearest-neighbor Ising model~\cite{Silva2013}. This approach
turns the search for the most nearly algebraic relaxation into an
optimization problem.

Mobility has also been shown to alter transition thresholds in other
nonequilibrium lattice models. In the synchronous
susceptible--infected--recovered (SIR) model, da Silva and Fernandes used
time-dependent simulations and power-law optimization to examine how
mobility changes the critical immunization probability~\cite{Silva2015}. In
a different setting, Fernandes, da Silva, and Gomes showed that exchange
diffusion changes the phase diagram of the Yaldram--Khan (YK)
surface-reaction model, including the appearance of a steady reactive phase
on square lattices~\cite{Fernandes2026}. These studies motivate examining
how local rearrangements affect collective behavior in the present
immune-system automaton, whose exchange rule allows all three cell types to
move.

Here we use the power-law optimization strategy of Ref.~\cite{Silva2012}
to investigate how cell mobility affects the phase diagram of the
probabilistic cellular automaton introduced by Tom\'e and Drugowich de
Fel\'icio~\cite{Tome1996}, inspired by the immune-system models of Brass
and collaborators~\cite{BrassJTB1994,BrassPRE1994}. This extends the earlier
stationary and dynamical studies of the nondiffusive model~\cite%
{Ortega1998,TomeDrugowich1998,Silva2005}. Exchanges
conserve the instantaneous numbers of all three cell types, yet change the
neighborhoods on which subsequent differentiation depends. They can
therefore change the phase diagram without directly changing the
magnetization during the exchange stage. Our objectives are to estimate the
critical line for several diffusion probabilities, compare it with published
nondiffusive results and a simple mean-field reference, and examine the
competing optimization peaks that occur near $p=0.9$. The analytical
development is restricted to what is needed to construct the mean-field line
in the $(p,r)$ plane.

Section~\ref{sec:model} introduces the stochastic dynamics and simulation protocol, derives the single-site mean-field line, and compares it with the published pair approximation. Section~\ref{sec:results} presents our main results, including the optimization method, the diffusion-dependent phase diagrams, and the competing fit-quality peaks at large $p$. Finally, Section~\ref{sec:conclusions} summarizes our key findings and discusses the open questions raised by the transient analysis.

\section{Model, diffusion, and the mean-field reference}

\label{sec:model}

We first specify the reaction and diffusion rules and the numerical
protocol. We then derive a single-site mean-field approximation that serves
as a baseline for comparison with the simulations and the published pair
approximation.

\subsection{Probabilistic cellular automaton and simulation protocol}

Each site $i$ of a square lattice carries a state $\sigma _{i}\in
\{-1,0,+1\} $, representing, respectively, a Th2, Th0, or Th1 cell. The
lattice contains $N=L^{2}$ sites and has periodic boundaries. Let $%
h_{i}=\sum_{j\in \partial i}\sigma _{j}$ be the sum over the four nearest
neighbors, and let $s_{i}=\mathrm{sgn}(h_{i})$, with $\mathrm{sgn}(0)=0$.
The reaction stage follows the rules of Ref.~\cite{Tome1996}: 
\begin{equation}
\begin{array}{rcl}
W(\sigma _{i}^{\prime }=+1\mid \sigma _{i}=0) & = & \dfrac{p}{2}(1+s_{i}), \\%
[6pt] 
W(\sigma _{i}^{\prime }=-1\mid \sigma _{i}=0) & = & \dfrac{p}{2}(1-s_{i}), \\%
[6pt] 
W(\sigma _{i}^{\prime }=0\mid \sigma _{i}=0) & = & 1-p, \\[6pt] 
W(\sigma _{i}^{\prime }=0\mid \sigma _{i}=\pm 1) & = & r, \\[6pt] 
W(\sigma _{i}^{\prime }=\pm 1\mid \sigma _{i}=\pm 1) & = & 1-r.%
\end{array}
\label{eq:rules}
\end{equation}

All sites are updated simultaneously, using their neighbors' states before
the reaction stage. Thus, a Th0 cell differentiates with total probability $%
p $, including when its neighborhood is tied; a differentiated cell is
replaced by Th0 with probability $r$. There is no direct Th1--Th2
conversion. The rules are invariant under $\sigma _{i}\mapsto -\sigma _{i}$.

After each synchronous reaction update, we perform $N$ exchange attempts. At
each attempt, a site is drawn uniformly at random, one of its four nearest
neighbors is chosen with probability $1/4$, and the two states are exchanged
with probability $\alpha$. Successive attempts act on the current
configuration. Random site choices allow repeated selection within a sweep.
All three cell types participate, and swapping identical states leaves the
configuration unchanged. One Monte Carlo step (MCS) comprises one reaction
sweep followed by these $N$ exchange attempts. In particular, $\alpha=1$
retains the reaction stage and accepts every exchange attempt; it is not a
dynamics consisting of diffusion alone.

We initialize every site in the Th1 state. The observable used in the Monte
Carlo analysis is the ensemble-averaged magnetization, 
\begin{equation}
\langle m(t)\rangle =\frac{1}{N_{\mathrm{run}}N}\sum_{j=1}^{N_{\mathrm{run}%
}}\sum_{i=1}^{N}\sigma _{i}^{(j)}(t).  \label{eq:observables}
\end{equation}%
Here $j$ labels independent realizations, and $m(t)$ is the population
imbalance per site in a single realization. The initial value is $m(0)=1$.
Each exchange preserves the numbers of all three cell types and the
magnetization of every realization, and hence also $\langle m(t)\rangle$. It changes spatial
correlations and therefore the probabilities of local majorities in
subsequent reaction updates. We study $\alpha =0,0.1,0.2,0.3,0.5$, and $1$,
using $L=256$ and $N_{\mathrm{run}}=400$ independent realizations. Each
realization lasts $N_{\mathrm{MC}}=150$ MCS.

\subsection{Single-site closure and critical line}

For the analytical description, let $x_t$, $y_t$, and $z_t$ denote the
homogeneous one-site probabilities of Th1, Th2, and Th0, respectively, with $%
x_t+y_t+z_t=1$. We introduce the total differentiated density $%
q_t=x_t+y_t=1-z_t$ as an auxiliary variable for this calculation; the fully
Th1 initial state gives $q_0=1$. The corresponding magnetization is $%
m_t=x_t-y_t$, whose evolution in the single-site closure approximates $\langle m(t)\rangle$%
. In this approximation, the central site and its four neighbors are
statistically independent.

Let $B_+$, $B_-$, and $B_0$ be the probabilities that the neighborhood has a
Th1 majority, a Th2 majority, or a tie, respectively. These probabilities
are evaluated at time $t$ and satisfy $B_++B_-+B_0=1$. A site can be in
state Th1 at time $t+1$ in two ways. It may already be Th1 and avoid
replacement, contributing $(1-r)x_t$. Alternatively, it may be Th0 and
differentiate into Th1, with probability $p$ in a Th1-majority neighborhood
or $p/2$ in a tied neighborhood. Independence of the central site and its
neighbors therefore gives 
\begin{equation}
x_{t+1}=(1-r)x_t+pz_t\left(B_++\frac{B_0}{2}\right).  \label{eq:xtmais1}
\end{equation}
The analogous balance for Th2 is 
\begin{equation}
y_{t+1}=(1-r)y_t+pz_t\left(B_-+\frac{B_0}{2}\right).  \label{eq:ytmais1}
\end{equation}
A site is Th0 at the next step if it remains undifferentiated or if a
differentiated cell is replaced. Thus, 
\begin{equation}
z_{t+1}=(1-p)z_t+r(x_t+y_t).
\end{equation}

Subtracting Eq.~\eqref{eq:ytmais1} from Eq.~\eqref{eq:xtmais1} yields 
\begin{equation*}
\begin{array}{rcl}
m_{t+1}=x_{t+1}-y_{t+1} & = & (1-r)m_{t}+pz_{t}\langle \xi \rangle  \\[4pt]
& = & (1-r)m_{t}+p(1-q_{t})\langle \xi \rangle ,%
\end{array}%
\end{equation*}%
where $\xi $ is the sign of the neighborhood sum and 
\begin{equation*}
\langle \xi \rangle =1\cdot B_{+}+(-1)\cdot B_{-}+0\cdot B_{0}=B_{+}-B_{-}.
\end{equation*}%
To evaluate these probabilities, we suppress the time subscripts. If the
four neighbors contain $a$ Th1, $b$ Th2, and $c$ Th0 cells, independence
gives the multinomial probability 
\begin{equation}
P(a,b,c)=\frac{4!}{a!b!c!}x^{a}y^{b}z^{c},\qquad a+b+c=4.
\label{eq:multinomial}
\end{equation}%
The integers $a,b,c$ are nonnegative. This closure retains the discrete
majority rule by averaging the sign of the neighbor sum. With $\xi =\mathrm{%
sgn}(a-b)$, 
\begin{equation*}
\begin{array}{rcl}
\langle \xi \rangle  & = & \sum_{\xi =-1}^{1}\xi P(\xi ) \\[6pt]
&  &  \\ 
& = & \sum_{a+b+c=4}\mathrm{sgn}(a-b)P(a,b,c) \\[6pt]
&  &  \\ 
& = & \sum_{a+b+c=4}\mathrm{sgn}(a-b)\frac{4!}{a!b!c!}x^{a}y^{b}z^{c} \\[6pt]
&  &  \\ 
& = & \Pr (a>b)-\Pr (a<b)=B_{+}-B_{-}.%
\end{array}%
\end{equation*}%
Explicitly summing the configurations with a Th1 majority gives 
\begin{equation*}
\begin{array}{rcl}
B_{+}=\Pr (a>b) & = & \dfrac{4!}{4!0!0!}x^{4}+\dfrac{4!}{3!1!0!}x^{3}y+%
\dfrac{4!}{3!0!1!}x^{3}z \\[8pt]
&  & {}+\dfrac{4!}{2!1!1!}x^{2}yz+\dfrac{4!}{2!0!2!}x^{2}z^{2}+\dfrac{4!}{%
1!0!3!}xz^{3} \\[8pt]
& = & x^{4}+4x^{3}y+4x^{3}z+12x^{2}yz+6x^{2}z^{2}+4xz^{3}.%
\end{array}%
\end{equation*}%
Exchanging $x$ and $y$ gives the Th2-majority probability, 
\begin{equation*}
B_{-}=\Pr (a<b)=y^{4}+4y^{3}x+4y^{3}z+12y^{2}xz+6y^{2}z^{2}+4yz^{3}.
\end{equation*}%
The remaining configurations have $a=b$ and give $%
B_{0}=z^{4}+12xyz^{2}+6x^{2}y^{2}$. Substituting $x=(q+m)/2$, $y=(q-m)/2$,
and $z=1-q$ into $B_{+}-B_{-}$ yields 
\begin{equation}
\langle \xi \rangle =A(q)m-B(q)m^{3},  \label{eq:phi}
\end{equation}%
where 
\begin{equation}
A(q)=4-6q+6q^{2}-\frac{5}{2}q^{3},\qquad B(q)=2-\frac{3}{2}q.  \label{eq:ab}
\end{equation}

Adding Eqs.~\eqref{eq:xtmais1} and \eqref{eq:ytmais1} gives $%
q_{t+1}=(1-r)q_t+p(1-q_t)$. Together with Eq.~\eqref{eq:phi}, this yields
the closed density and magnetization maps, 
\begin{equation}
q_{t+1}=p+(1-p-r)q_t,  \label{eq:mapaq}
\end{equation}
\begin{equation}
m_{t+1}=\left[1-r+p(1-q_t)A(q_t)\right]m_t -p(1-q_t)B(q_t)m_t^3.
\label{eq:mapam}
\end{equation}
The density $q_t=x_t+y_t$ is an ensemble quantity, and Eq.~\eqref{eq:mapaq}
also holds exactly for the spatial model: the total probability of leaving
Th0 is $p$ regardless of the neighborhood, and exchanges conserve the number
of each cell type. In contrast, the magnetization map in Eq.~\eqref{eq:mapam}
requires spatial factorization.

At a fixed point, $q_{t+1}=q_t=q^*$, so Eq.~\eqref{eq:mapaq} gives $%
q^*=p/(p+r)$ for $p+r>0$. The symmetric state has $x^*=y^*$ and hence $m^*=0$%
, which satisfies Eq.~\eqref{eq:mapam}. To examine its stability, we
introduce a small perturbation $m_t=\varepsilon_t$, with $%
|\varepsilon_t|\ll1 $, about $(q^*,0)$. The cubic term is negligible to
first order, and a density perturbation contributes to the magnetization
equation only at higher order. Consequently, 
\begin{equation*}
\varepsilon_{t+1}=\Lambda\varepsilon_t, \qquad
\varepsilon_t=\Lambda^t\varepsilon_0,
\end{equation*}
where the magnetization multiplier is 
\begin{equation}
\Lambda=1-r+p(1-q^*)A(q^*).  \label{eq:lambda}
\end{equation}
A perturbation decays when $|\Lambda|<1$ and grows when $|\Lambda|>1$. Here $%
\Lambda\geq0$ in the probability domain, so the symmetric state loses
stability through the magnetization mode at $\Lambda=1$. At this threshold, $%
r=p(1-q^*)A(q^*)$. Using $p(1-q^*)=rq^*$ and taking $r>0$ reduces the
condition to $q_cA(q_c)=1$. Writing $r_c=kp$, so that $q_c=1/(1+k)$, then
gives 
\begin{equation}
2k^4-4k-1=0,\qquad k=1.3341574471\ldots,\qquad r_c^{\mathrm{MF}}(p)=kp.
\label{eq:retacritica}
\end{equation}
The positive root is unique. The physical segment ends at $%
(p,r)=(1/k,1)\simeq(0.74954,1)$; its continuation beyond $r=1$ lies outside
the probability domain. In the interior of the domain, the density
multiplier $1-p-r$ has modulus less than one. Moreover, $B(q)>0$ for $0\leq
q\leq1$, so the cubic term limits the growth of $m$ and the local
symmetry-breaking bifurcation is continuous within this closure. This does
not determine the order of the transition in the spatial model.

The absence of $\alpha$ from Eq.~\eqref{eq:retacritica} follows from the
homogeneous factorization. State-independent exchanges preserve a
homogeneous product distribution, while the single-site closure discards the
correlations through which mobility influences subsequent reactions.
Diffusion therefore does not shift this mean-field line. The Monte Carlo
phase diagram can nevertheless depend on $\alpha$. Furthermore, $\alpha=1$
does not correspond to infinite mixing, since only $N$ nearest-neighbor
exchange attempts are made per MCS.

\subsection{Comparison with the published pair approximation}

The pair approximation of Tom\'e and Drugowich de Fel\'icio retains
nearest-neighbor joint probabilities~\cite{Tome1996}. The instability of the
symmetric fixed point is governed by the linearized map $J$ for the
magnetization $m$ and the bond imbalance $\phi=P(+1,0)-P(-1,0)$, as in
Eq.~(40) of Ref.~\cite{Tome1996}. The leading eigenvalue reaches $+1$ on the
critical line, so $\det(I-J)=0$. Evaluating this determinant for $r>0$ using
the conditional pair factorization in Eq.~(34) of Ref.~\cite{Tome1996} gives 
\begin{equation}
1-(1-r)(1-p-r)=p A(q^*)+ 3p(1-p-r)(1-q^*)\left(1-q^*+\frac{(q^*)^2}{2}%
\right),  \label{eq:paircritical}
\end{equation}
where $q^*=p/(p+r)$ and $A(q)$ is defined in Eq.~\eqref{eq:ab}.\footnote{%
Using the notation of Ref.~\cite{Tome1996}, direct enumeration of the local
transitions gives $9/2$ for the coefficient of $\psi^2w$ in the $prz^{-3}$
term of $A_{22}$, whereas Eq.~(44) of that reference prints $9/4$. At $%
p=0.30 $, the respective roots are $r_c\simeq0.374$ and $0.334$. The former
agrees with Fig.~2 of that reference.} The bond imbalance $\phi$ is retained
as an independent variable. In the single-site closure it is instead
constrained by $\phi=(1-q^*)m$ at linear order, leading to Eq.~%
\eqref{eq:lambda}. We use the approximate digitization of Fig.~2 of Ref.~%
\cite{Tome1996} as the nondiffusive pair benchmark. The second published
reference is the Monte Carlo critical line digitized from Fig.~4 of Ortega
et al.~\cite{Ortega1998}.

For example, at $p=0.30$, the single-site prediction is $r_c^{\mathrm{MF}%
}=0.40025$, whereas the digitized pair curve gives approximately $0.374$.
Both exceed the Monte Carlo estimate $r_c\simeq0.19$ reported in Ref.~\cite%
{Tome1996}, shown as a star in our maps. The later study reports $%
r_c=0.198\pm0.002$ from a surface-correlation analysis~\cite{Ortega1998};
the historical star and that later estimate should not be conflated. The
single-site and pair curves cross, so retaining pairs does not move the
estimate in the same direction at every $p$. These comparisons concern the
location of the transition, not an estimate of its critical exponents.

\section{Results}

\label{sec:results}

We first describe how power-law optimization is used to estimate the
critical line. We then examine representative relaxation curves and
one-dimensional scans, followed by the full diffusion-dependent diagrams and
the competing peaks at large $p$.

\subsection{Power-law optimization and the logarithmic fit-quality index}

At a continuous transition, relaxation from an ordered state is expected to
admit an intermediate-time regime of the form 
\begin{equation}
\left\langle m(t)\right\rangle \sim t^{-\frac{\beta }{\nu z}}
\end{equation}%
after microscopic transients and before finite-size saturation~\cite%
{Janssen1989,Schulke1996,Jaster1999,Zheng2000,Silva2013}. Here $z$ is the
dynamic critical exponent, while $\beta$ and $\nu$ are the static
order-parameter and correlation-length exponents, respectively. In this
section, $z$ denotes an exponent, whereas $z_t$ in the mean-field calculation
denotes the Th0 density. Following the optimization strategy
of Refs.~\cite{Silva2012,Silva2013}, we scan $r$ at fixed $p$ and $\alpha $
and fit 
\begin{equation}
Y_{t}=\ln \left\langle m(t)\right\rangle ,\qquad X_{t}=\ln t,\qquad \widehat{%
Y}_{t}=a+bX_{t},\qquad t_{\min }\leq t\leq t_{\max }.  \label{eq:fit}
\end{equation}%
The fit includes an intercept and a free slope; no Ising exponent is
imposed. The logarithm is taken after averaging the magnetization over the $%
N_{\mathrm{run}}=400$ realizations. Each realization lasts $N_{\mathrm{MC}%
}=150$ MCS, and we fit every integer time in the inclusive interval $t_{\min
}=30$ to $t_{\max }=150$ MCS, giving 121 sampled times. Exploratory checks
showed no appreciable changes for the lower cutoffs examined above 10 MCS;
we adopt 30 MCS throughout to reduce the contribution of early transients.
The same window is used across all scans.

For a valid, nonconstant series with positive $\langle m(t)\rangle$ throughout this window,
define 
\begin{equation}
\begin{array}{rcl}
\mathrm{SSE} & = & \displaystyle\sum_{t=t_{\min}}^{t_{\max}} (Y_t-\widehat{Y}%
_t)^2, \\[8pt] 
\mathrm{SST} & = & \displaystyle\sum_{t=t_{\min}}^{t_{\max}} (Y_t-\overline{Y%
})^2, \\[8pt] 
\overline{Y} & = & \displaystyle\frac{1}{t_{\max}-t_{\min}+1}
\sum_{t=t_{\min}}^{t_{\max}}Y_t,\qquad R^2=1-\frac{\mathrm{SSE}}{\mathrm{SST}%
}.%
\end{array}
\label{eq:r2}
\end{equation}
Values of $R^2$ close to one indicate that the time series is nearly linear
in log--log coordinates over the selected interval. To make differences
between high-quality fits more visible, we define the \emph{logarithmic
fit-quality index} (LFQI), 
\begin{equation}
\mathcal{Q}=-\log_{10}(1-R^2) =\log_{10}\left(\frac{\mathrm{SST}}{\mathrm{SSE%
}}\right).  \label{eq:quality}
\end{equation}

This is a dimensionless representation of fit quality: $\mathcal{Q}=2,3$,
and $4$ correspond, respectively, to residual fractions $10^{-2},10^{-3}$,
and $10^{-4}$ of the total squared variation of $\ln\langle m(t)\rangle$. A unit increase
means a tenfold reduction in the unexplained fraction. The base is
explicitly ten to match the figures.

The negative-logarithm form has a formal resemblance to expressions used in
statistical thermodynamics. Here, however, $1-R^2$ is a residual fraction,
not a Boltzmann weight or a normalized probability of a physical state. We
therefore do not assign $\mathcal{Q}$ the meaning of entropy, free energy,
or a thermodynamic potential. Its role is to display differences between
high-quality fits that are difficult to distinguish on a linear $R^2$ scale.
Since $d\mathcal{Q}/dR^2=[\ln(10)(1-R^2)]^{-1}>0$, it neither changes the
ordering of fits nor creates additional local maxima.

For the sampled set $\mathcal{G}_r$ of replacement probabilities, our
estimated critical line is 
\begin{equation}
\widehat r_c(p,\alpha) =\mathop{\mathrm{arg\,max}}_{r\in\mathcal{G}_r\,;\ 
\mathrm{valid\ fit}}\ R^2(p,r;\alpha) =\mathop{\mathrm{arg\,max}}_{r\in%
\mathcal{G}_r\,;\ \mathrm{valid\ fit}}\ \mathcal{Q}(p,r;\alpha).
\label{eq:optimum}
\end{equation}
The plotted scans use increments of $0.01$ in $p$ and $r$. The selected
points are joined without smoothing; an exact tie is resolved by taking the
smaller $r$. The mesh spacing is a numerical resolution, not a statistical
confidence interval. The transformation in Eq.~\eqref{eq:quality} also does
not increase the statistical information in the underlying simulations.

In the numerical output, the value $R^2=-1$ is a sentinel assigned to
invalid or nonfinite fits. It is not a measured coefficient of
determination. Such entries are excluded from Eq.~\eqref{eq:optimum}; if an
entire slice is invalid, no critical estimate should be assigned. In the
figures, the sentinel occupies the bottom of the heatmap scale and maps to $%
-\log_{10}2\simeq-0.30103$ in the one-dimensional panels. The resulting flat
floor has no physical interpretation. For ordinary least squares with an
intercept, a valid in-sample $R^2$ lies between zero and one. Exact
numerical fits with $R^2=1$ require special handling of the logarithm; the
plotting convention caps the index at 12 using a residual floor of $10^{-12}$%
. None of the reported maxima below reaches this cap.

\subsection{Magnetization relaxation and representative one-dimensional scans%
}

\begin{figure}[tbph]
\centering
\includegraphics[width=15.60cm]{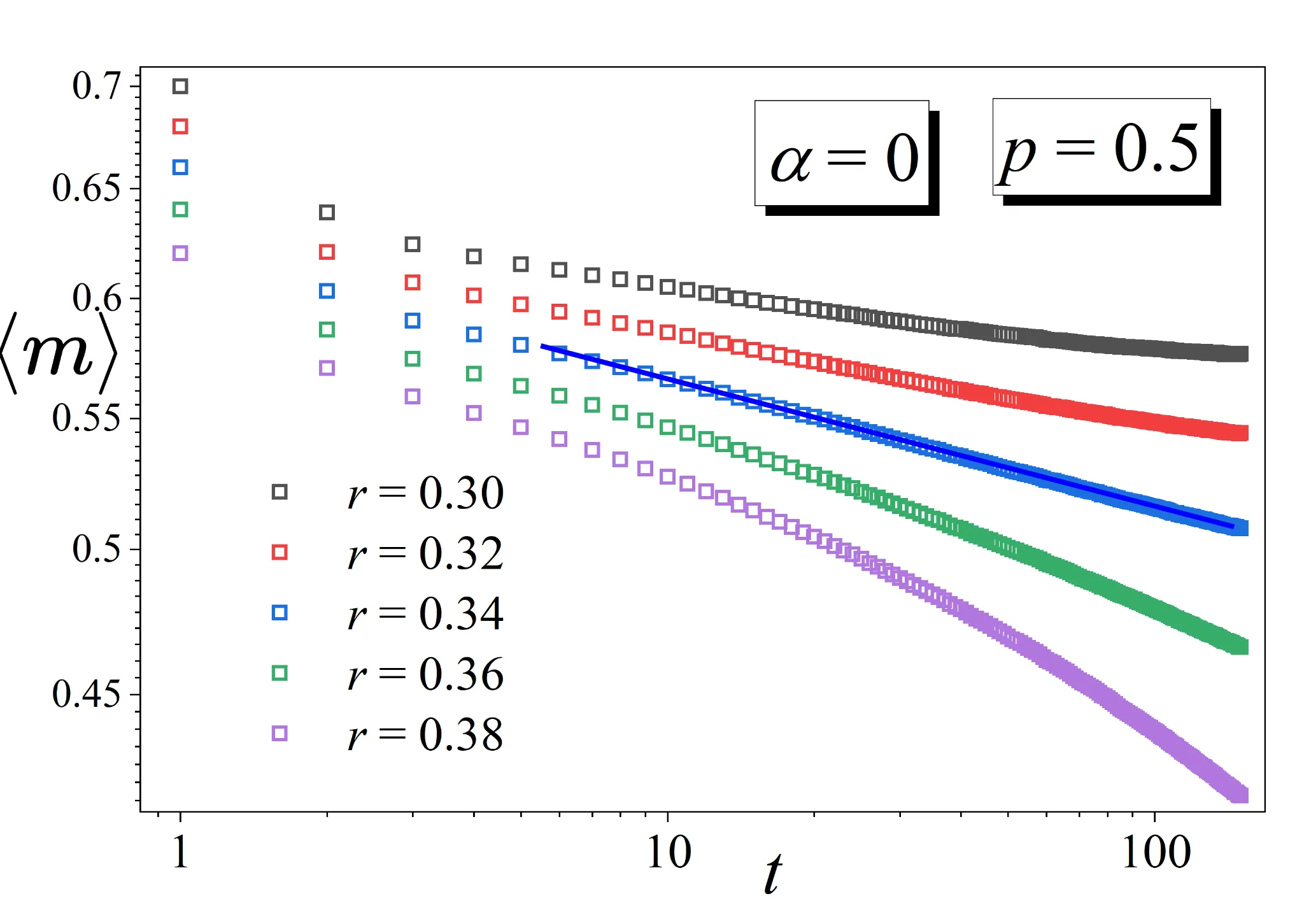}
\caption{Ensemble-averaged magnetization $\langle m(t)\rangle $ at $p=0.5$
and $\protect\alpha =0$ for $r=0.30$, $0.32$, $0.34$, $0.36$, and $0.38$, on
logarithmic axes. Simulations start with all sites in Th1 on a periodic $%
256\times 256$ lattice and are averaged over 400 realizations. The blue
reference segment highlights the nearly algebraic relaxation at $r=0.34$.
Although the full transient is displayed, the optimization uses $30\leq
t\leq 150$.}
\label{fig:magnetization}
\end{figure}

Figure~\ref{fig:magnetization} first illustrates the procedure without
diffusion. At $p=0.5$, the curves for $r=0.30$ and $0.32$ flatten relative
to the nearly straight intermediate curve, whereas those for $r=0.36$ and $%
0.38$ decay more rapidly and bend away from it. The trajectory at $r=0.34$
is the most nearly algebraic of this set over the displayed late-time
interval. This visual comparison locates the candidate transition
qualitatively, without requiring a predetermined decay exponent.

\begin{figure}[p]
\centering
{\small \textbf{(a)}\quad $p=0.2$, $\alpha=1$}
\par
\smallskip \includegraphics[width=10.35cm]{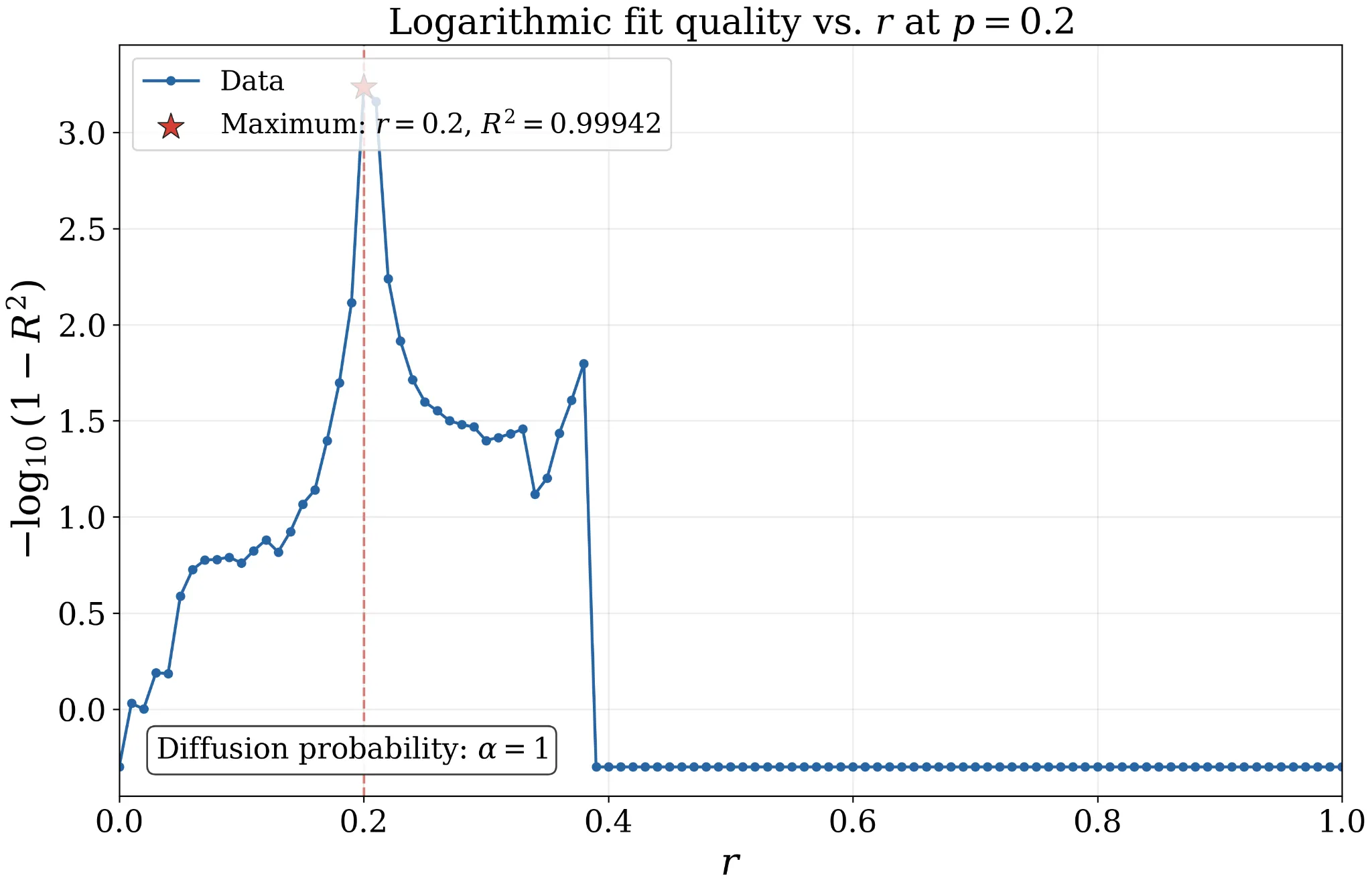}
\par
\smallskip {\small \textbf{(b)}\quad $p=0.5$, $\alpha=0$}
\par
\smallskip \includegraphics[width=10.35cm]{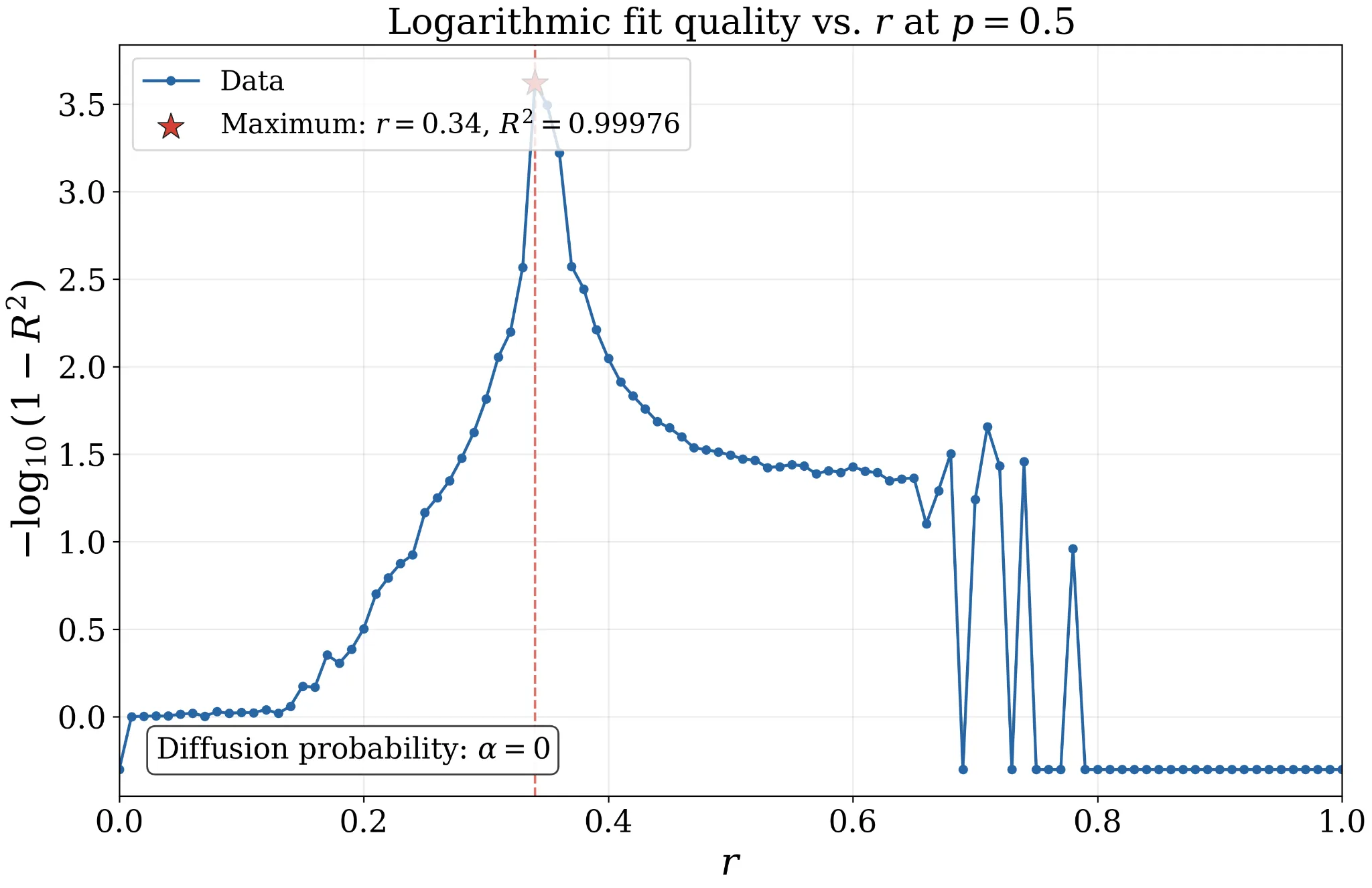}
\par
\smallskip {\small \textbf{(c)}\quad $p=0.6$, $\alpha=0.5$}
\par
\smallskip \includegraphics[width=10.35cm]{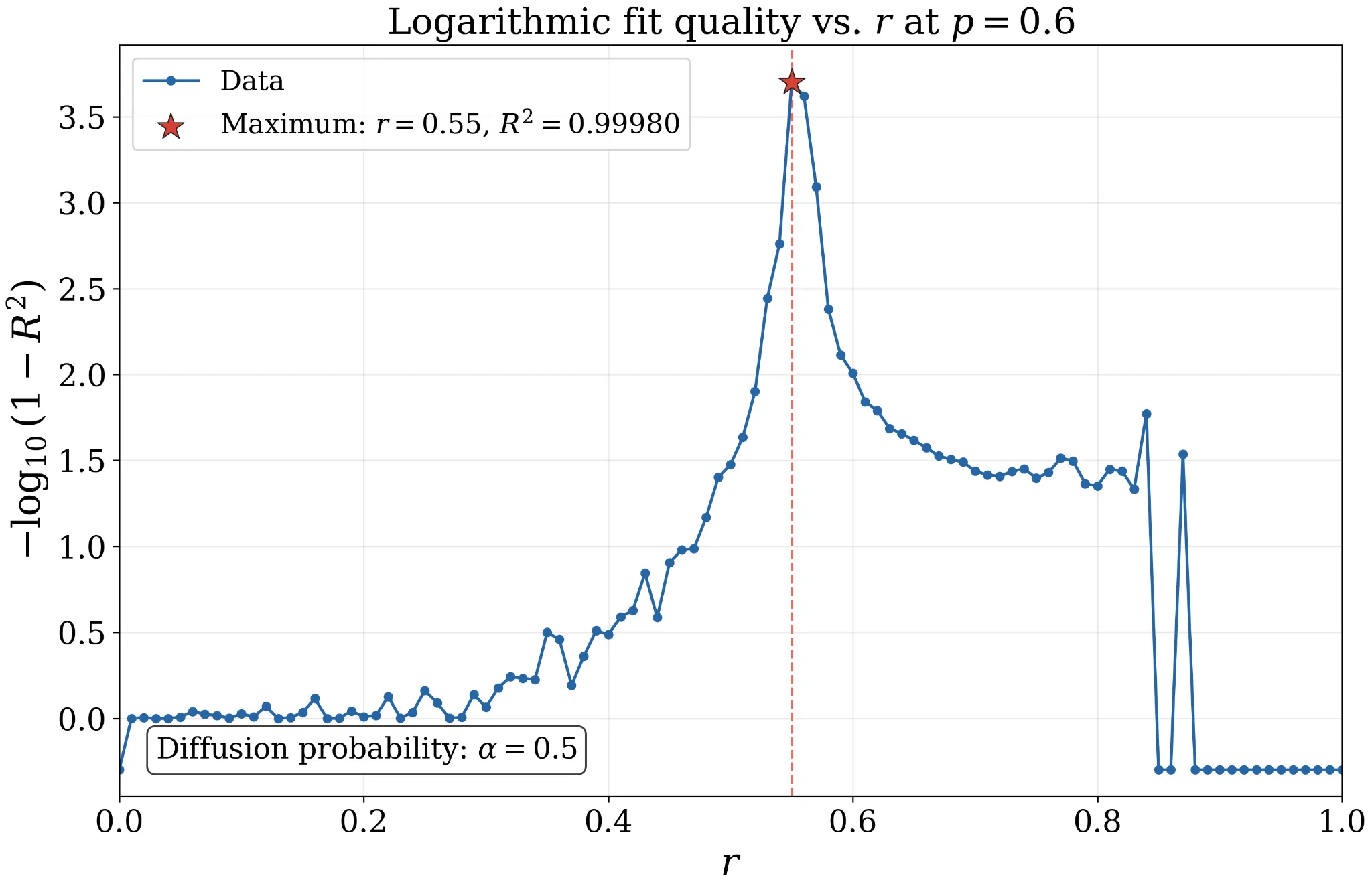}
\par
\smallskip
\caption{Logarithmic fit-quality index $\mathcal{Q}=-\log _{10}(1-R^{2})$
versus $r$ for three fixed $(p,\protect\alpha )$ pairs. Stars and dashed
vertical lines identify the sampled maxima: (a) $\protect\widehat{r}_{c}=0.20
$, (b) $0.34$, and (c) $0.55$. The values of $R^{2}$ are given in the
legends. Lines connect sampled values. The floor at $-\log _{10}2$ marks
invalid fits stored as $R^{2}=-1$ and is excluded from the optimization.}
\label{fig:optimization}
\end{figure}

Figure~\ref{fig:optimization} quantifies the same idea for three
representative parameter combinations. At $(p,\alpha)=(0.2,1)$, the maximum
occurs at $r=0.20$ with $R^2=0.99942$. At $(0.5,0)$, it occurs at $r=0.34$
with $R^2=0.99976$, consistent with Fig.~\ref{fig:magnetization}. At $%
(0.6,0.5)$, the selected value is $r=0.55$ with $R^2=0.99980$. The
corresponding indices are approximately $3.237$, $3.620$, and $3.699$,
calculated from the displayed, rounded coefficients. Each case has a
well-separated dominant peak despite less regular behavior away from the
optimum.

These three examples illustrate the method at different differentiation and
diffusion probabilities. They do not, by themselves, isolate the effect of
changing $\alpha$, because $p$ changes between panels. That comparison
requires the two-dimensional diagrams, where the estimated lines can be
compared at the same $p$. Nor is the height or width of an LFQI peak an
uncertainty bar on $r_c$: uncertainty requires repeated sampling or
resampling of independent trajectories.

\subsection{Diffusion-dependent phase diagrams}

\begin{figure}[p]
\centering
{\small \textbf{(a)}\quad $\alpha=0$}
\par
\smallskip \includegraphics[width=12.65cm]{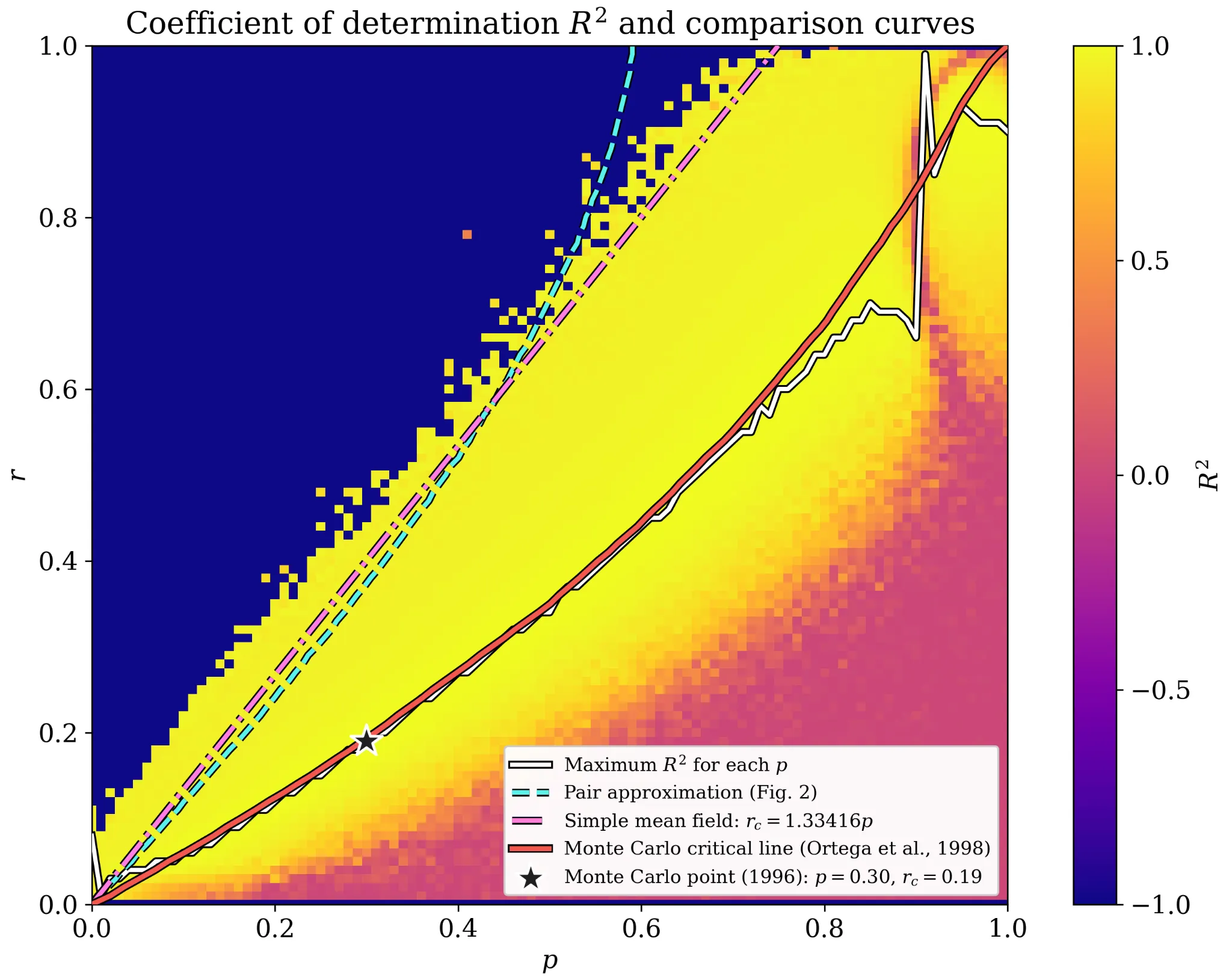}
\par
\smallskip {\small \textbf{(b)}\quad $\alpha=0.1$}
\par
\smallskip \includegraphics[width=12.65cm]{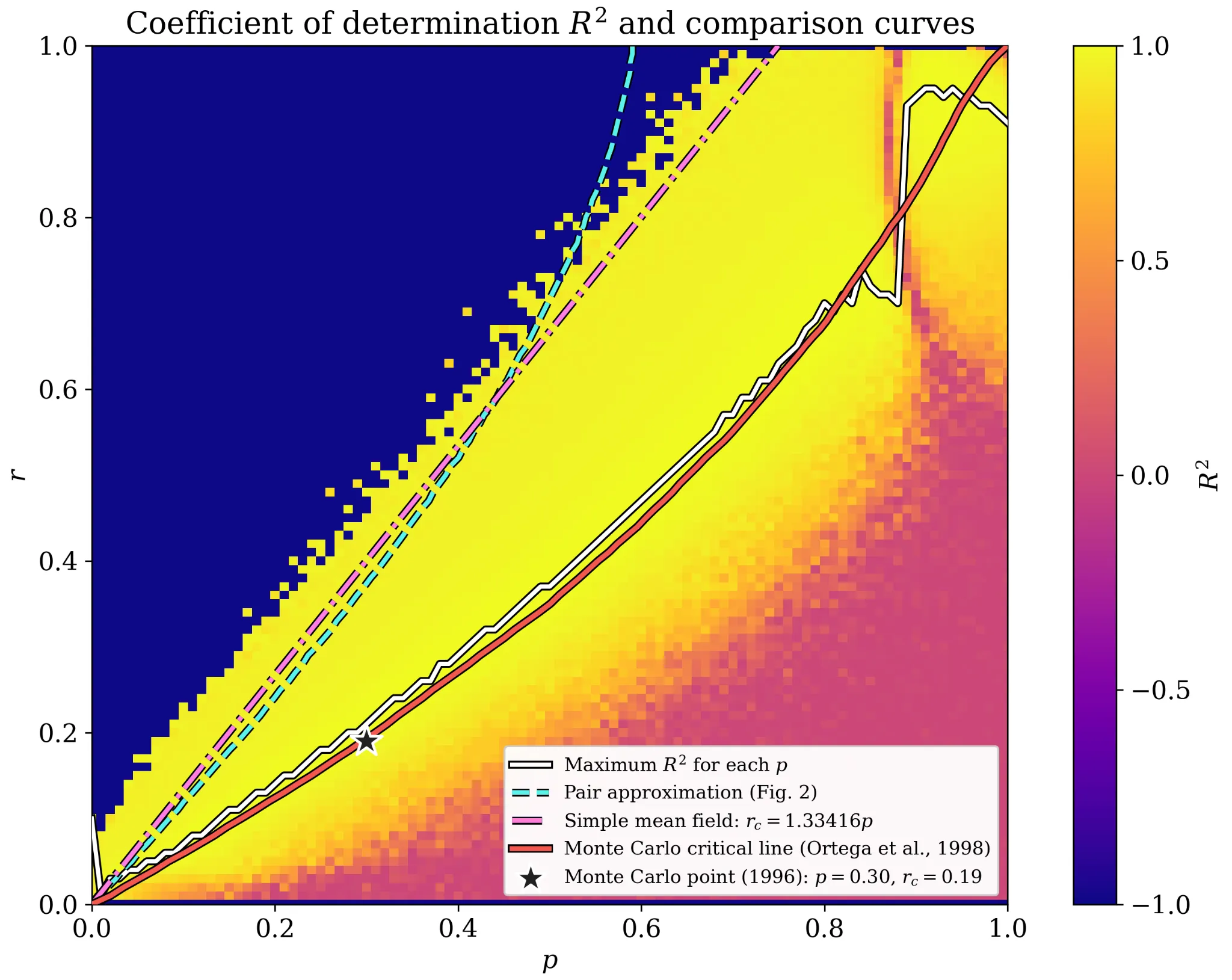}
\par
\smallskip
\caption{Coefficient-of-determination maps and estimated critical lines for
(a) $\protect\alpha=0$ and (b) $0.1$. White: maximum valid $R^2$ at each
sampled $p$. Cyan dashed: pair approximation digitized from Fig.~2 of Ref.~%
\protect\cite{Tome1996}; ``Fig.~2'' in the embedded legend refers to that
reference. Pink dash-dotted: single-site mean field, $r_c=1.3341574471p$.
Coral: Monte Carlo line digitized from Fig.~4 of Ref.~\protect\cite%
{Ortega1998}. Star: $(0.30,0.19)$ from Ref.~\protect\cite{Tome1996}.
Published reference curves and the star are nondiffusive benchmarks. Dark
blue at $R^2=-1$ denotes invalid fits, not a physical phase.}
\label{fig:maps01}
\end{figure}

\begin{figure}[p]
\centering
{\small \textbf{(a)}\quad $\alpha=0.2$}
\par
\smallskip \includegraphics[width=12.65cm]{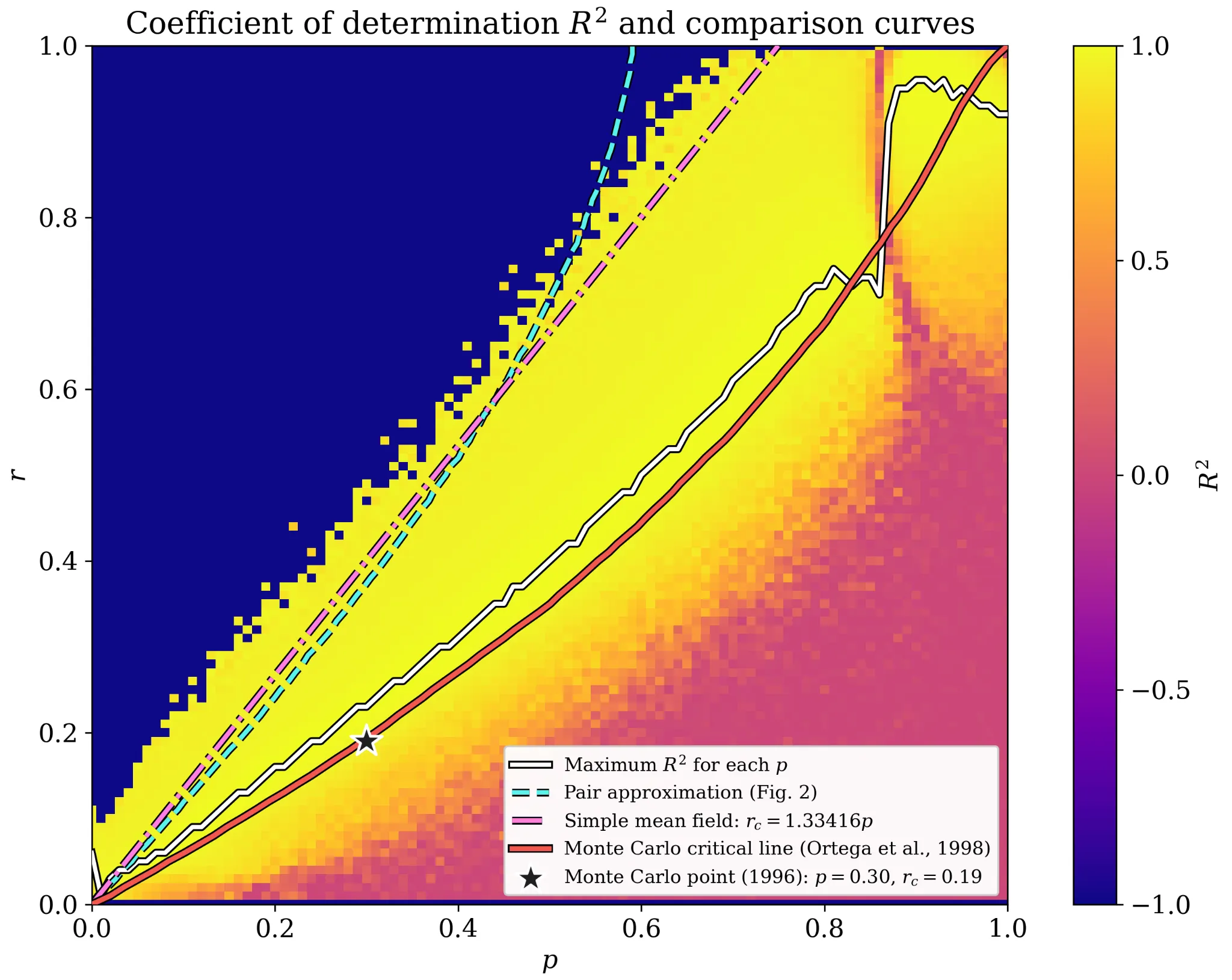}
\par
\smallskip {\small \textbf{(b)}\quad $\alpha=0.3$}
\par
\smallskip \includegraphics[width=12.65cm]{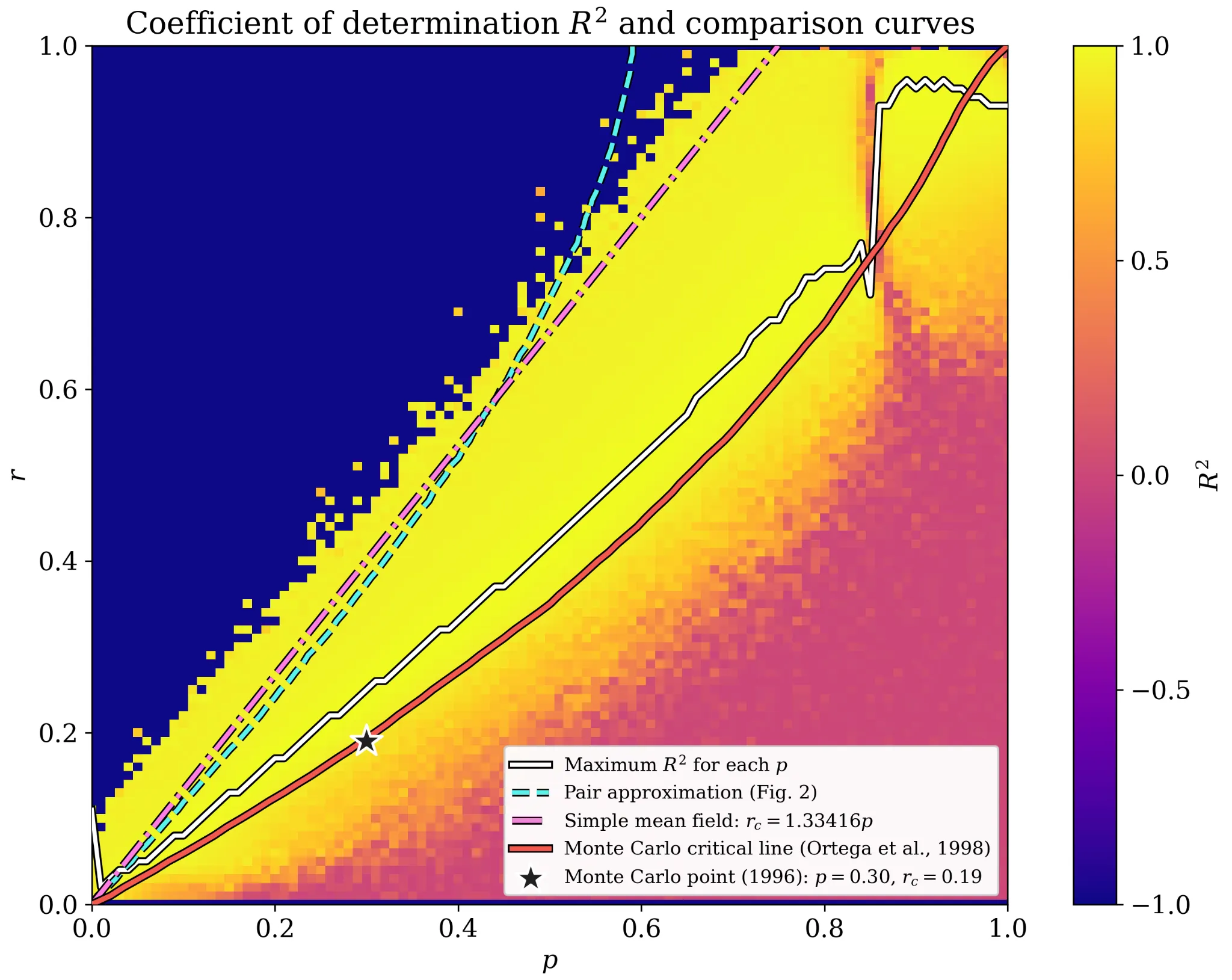}
\par
\smallskip
\caption{Coefficient-of-determination maps for (a) $\protect\alpha=0.2$ and
(b) $0.3$. Colors and reference curves have the meanings specified in Fig.~%
\protect\ref{fig:maps01}. The white optimization line is recalculated for
each diffusion probability; the cyan pair and coral Monte Carlo reference
curves remain the published $\protect\alpha=0$ benchmarks. The regular part
of the estimated critical line moves towards larger $r$ relative to the
nondiffusive simulation curve. The lower color-scale endpoint marks invalid
fits.}
\label{fig:maps23}
\end{figure}

\begin{figure}[p]
\centering
{\small \textbf{(a)}\quad $\alpha=0.5$}
\par
\smallskip \includegraphics[width=12.65cm]{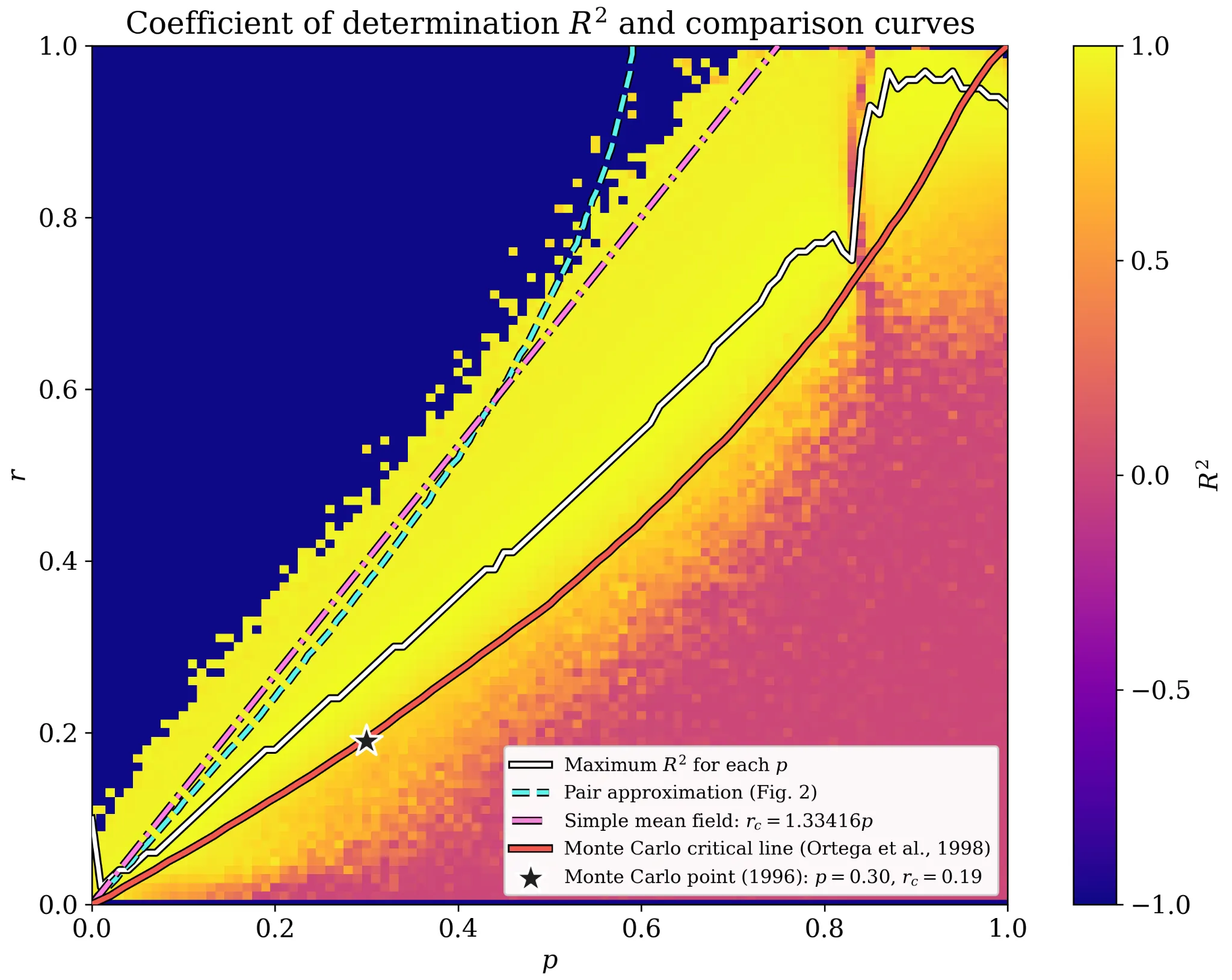}
\par
\smallskip {\small \textbf{(b)}\quad $\alpha=1$}
\par
\smallskip \includegraphics[width=12.65cm]{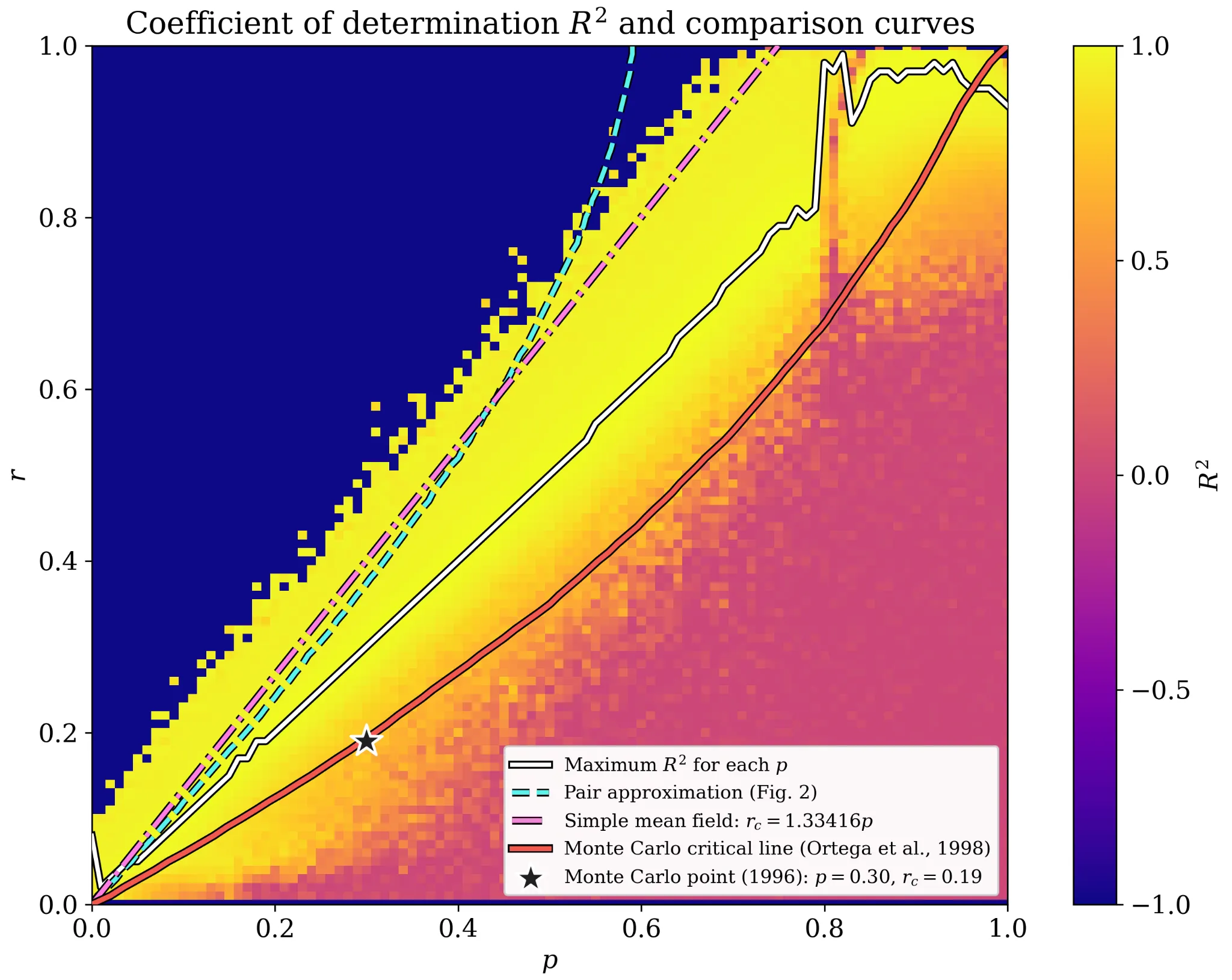}
\par
\smallskip
\caption{Coefficient-of-determination maps for (a) $\protect\alpha=0.5$ and
(b) $1$. The white curves estimate the critical line from transient
relaxation; the analytical and published Monte Carlo references are defined
in Fig.~\protect\ref{fig:maps01}. The shift towards larger $r$ is more
pronounced along the regular portion of the line. Near large $p$, the
optimizer changes between separated fit-quality regions. At $\protect\alpha%
=1 $, reactions still occur at every MCS, followed by $L^2$ accepted
exchange attempts. Invalid fits remain at the bottom of the color scale.}
\label{fig:maps51}
\end{figure}

Figures~\ref{fig:maps01}--\ref{fig:maps51} show the estimated phase diagrams
for the six diffusion probabilities. Colors represent the original $R^2$,
with the invalid-fit sentinel at the bottom of the scale. The white curve is
the optimization estimate in Eq.~\eqref{eq:optimum}. The cyan dashed curve
is the digitized pair approximation of Ref.~\cite{Tome1996}, the pink
dash-dotted line is Eq.~\eqref{eq:retacritica}, and the coral curve is the
digitized Monte Carlo boundary of Ref.~\cite{Ortega1998}. The star retains
the original $(p,r_c)=(0.30,0.19)$ Monte Carlo reference~\cite{Tome1996}.
The published pair and Monte Carlo curves refer to zero diffusion and are
repeated as fixed benchmarks in every panel; they are not predictions
recomputed at each $\alpha$.

At $\alpha=0$, Fig.~\ref{fig:maps01}(a), the estimated critical line follows
the published Monte Carlo boundary reasonably closely over the low- and
intermediate-$p$ region. This agreement connects the transient optimization
to the earlier stationary-state analysis. It is considerably closer there to
the published simulation curve than to either analytical approximation. The
comparison is graphical: the digitized references and the discrete
optimization mesh do not justify assigning precision beyond their respective
resolutions.

The change with diffusion is visible in the fit-quality maps themselves:
the location and shape of the region of high $R^2$ vary with $\alpha$.
Consequently, the sequence of maxima at fixed $p$, traced by the white
curve, also changes. Comparing Figs.~\ref{fig:maps01}(a) and
\ref{fig:maps51}, the white curves at $\alpha=0.5$ and $1$ depart markedly
from the nondiffusive optimum over a substantial part of the regular
branch. Thus, mobility changes which $(p,r)$ combinations yield the most
nearly algebraic relaxation within the common fitting window; the white
curve records this displacement of the fit-quality maxima.

Turning on diffusion shifts the regular portion of the estimated line
upwards at fixed $p$. The displacement is already visible at $\alpha=0.1$,
grows through $\alpha=0.2$ and $0.3$ in Fig.~\ref{fig:maps23}, and becomes
more pronounced at $\alpha=0.5$ and $1$ in Fig.~\ref{fig:maps51}.
Interpreting the low-$r$ side as the polarized phase, this trend is
consistent with mobility allowing polarization to persist at larger
replacement probabilities. Since the exchange stage does not change $m$
directly, the effect must act through the neighborhoods and correlations
entering subsequent differentiation updates.

The displacement towards the single-site line over part of the diagram is
consistent with a reduction of the influence of spatial correlations. It
does not demonstrate convergence to the mean-field limit. Nearest-neighbor
exchanges at a finite number of attempts per sweep leave a spatial system,
and the discrepancy from mean field remains substantial in parts of the
diagram. The published pair approximation is useful as a second analytical
reference, but its zero-diffusion curve cannot be interpreted as a
quantitative prediction for the diffusive simulations.

At large $p$, the white line develops an abrupt displacement towards large $%
r $. The location of this feature moves towards smaller $p$ as $\alpha$
increases in the displayed maps. Connecting the selected maxima can make
this change look like a discontinuity of a phase boundary. However, a global
optimizer also jumps when two separated local maxima exchange dominance. We
therefore examine the one-dimensional profiles before assigning a physical
interpretation to this part of the estimated line. The broad bright regions
of a linear $R^2$ heatmap additionally emphasize why the logarithmic index
is useful for resolving competing fits.

\subsection{Competing peaks near $p=0.9$ at zero diffusion}

\begin{figure}[p]
\centering
{\small \textbf{(a)}\quad $p=0.82$, $\alpha=0$}
\par
\smallskip \includegraphics[width=14.85cm]{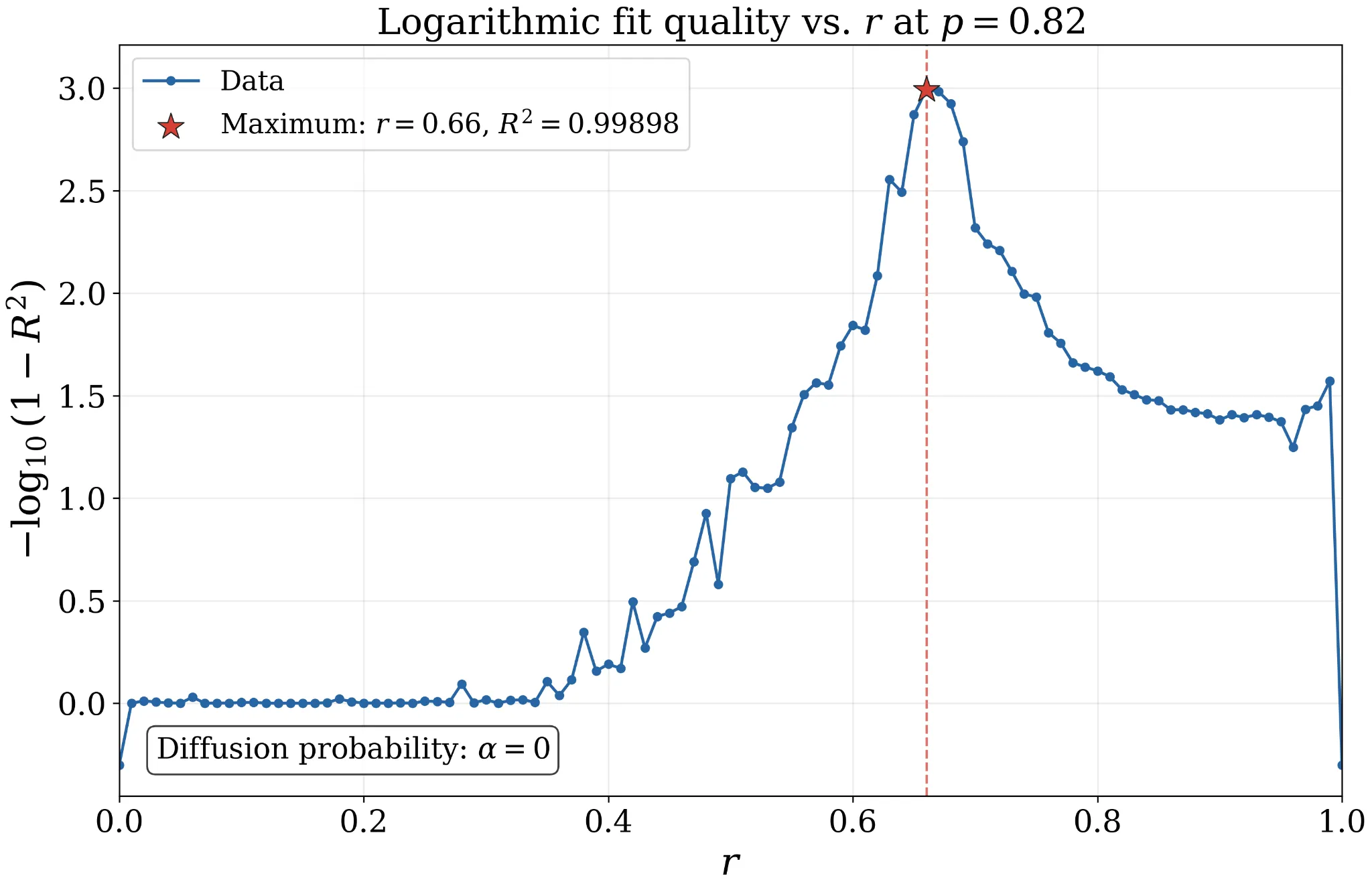}
\par
\smallskip {\small \textbf{(b)}\quad $p=0.88$, $\alpha=0$}
\par
\smallskip \includegraphics[width=14.85cm]{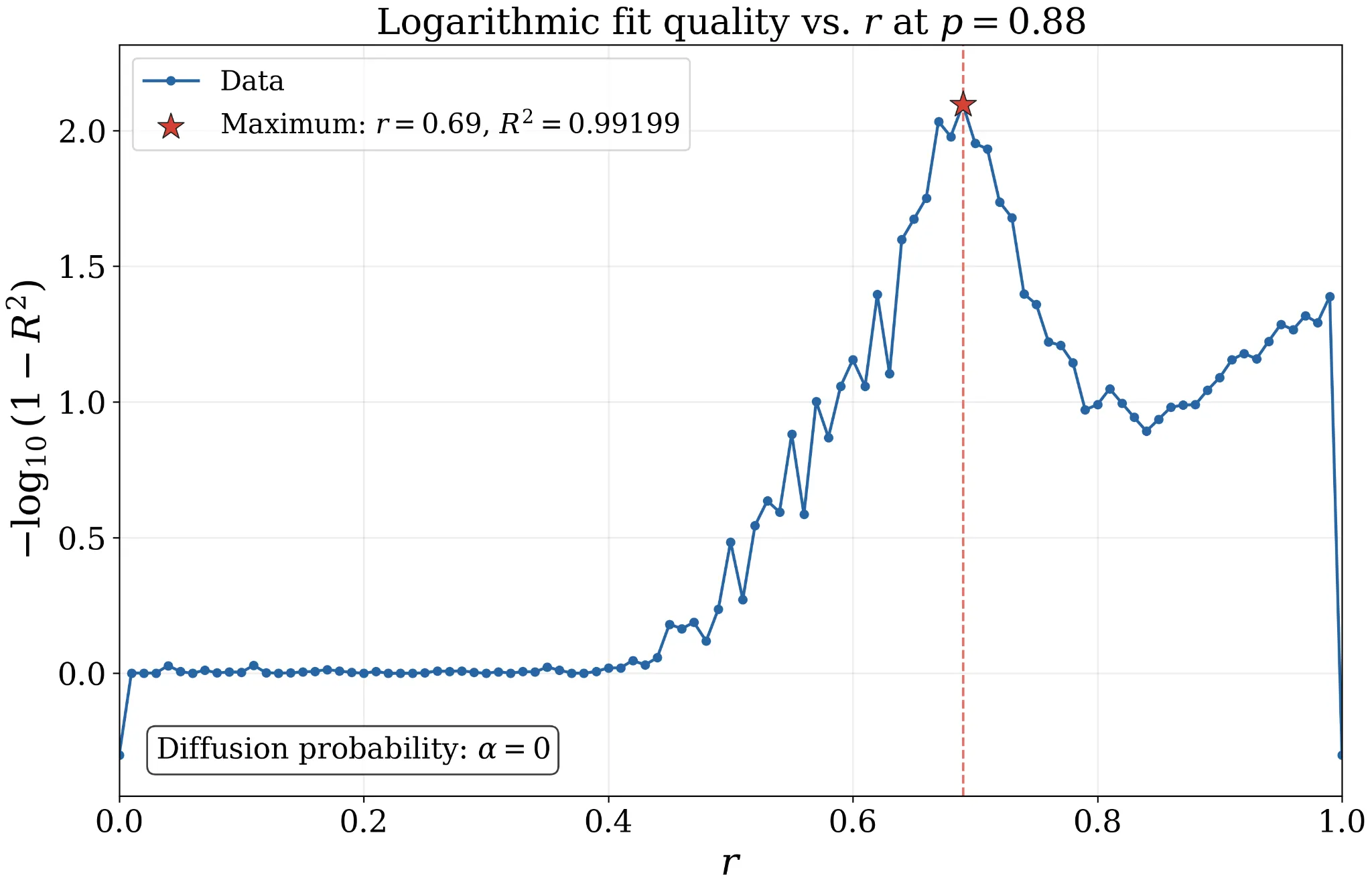}
\par
\smallskip
\caption{Approach to the region of competing fit-quality peaks at zero
diffusion. (a) At $p=0.82$, a dominant peak occurs at $r=0.66$ with $%
R^2=0.99898$. (b) At $p=0.88$, the dominant peak is at $r=0.69$ with $%
R^2=0.99199$, and the index rises again towards the high-$r$ end. The
ordinate is the LFQI of Eq.~\eqref{eq:quality}. Stars identify global
sampled maxima; invalid-fit markers lie at $-\log_{10}2$.}
\label{fig:highp_before}
\end{figure}

\begin{figure}[htbp]
\centering
\includegraphics[width=15.60cm]{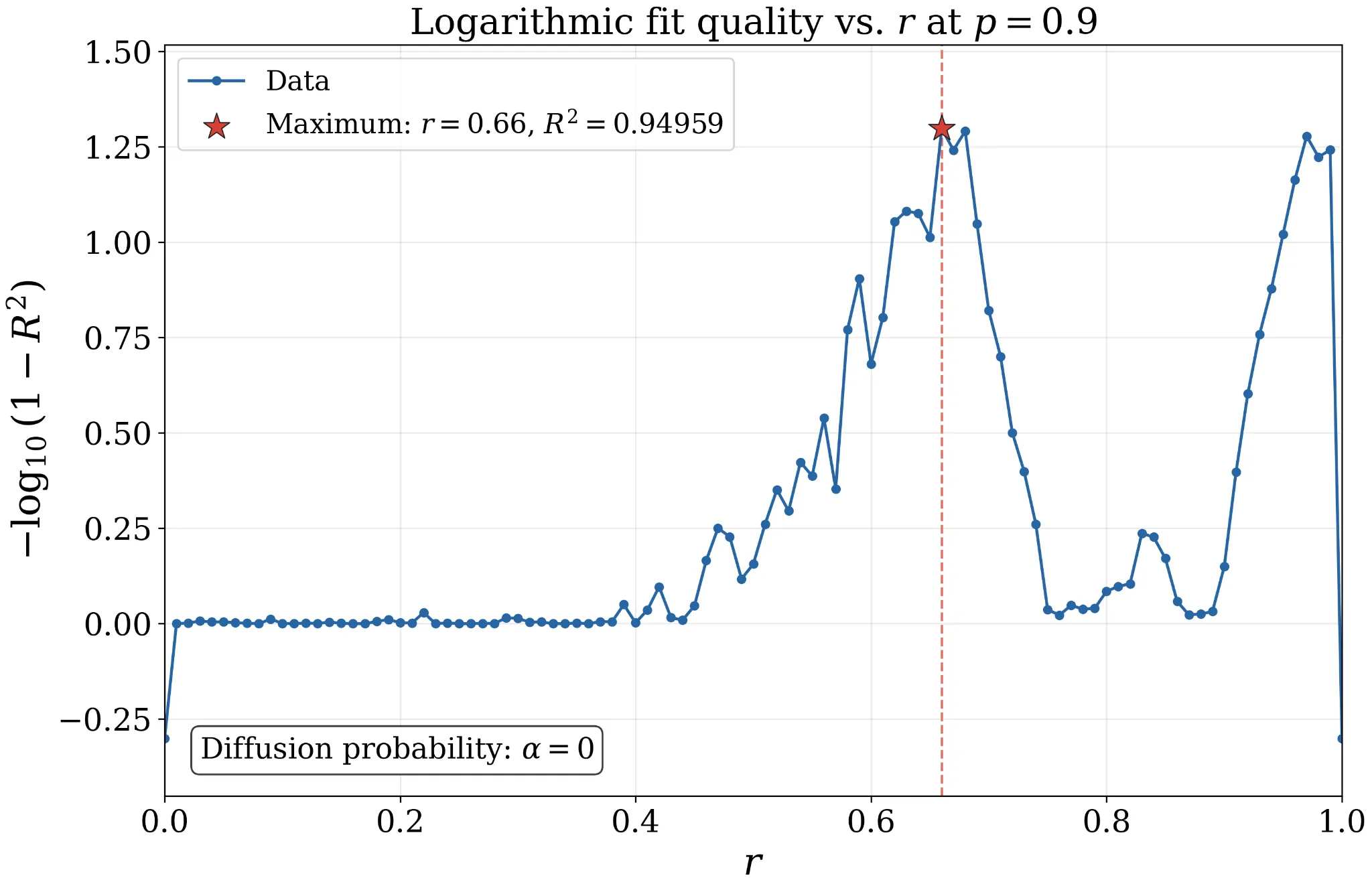}
\caption{Competing fit-quality peaks at $p=0.90$ and $\protect\alpha=0$. The
selected maximum is at $r=0.66$, with $R^2=0.94959$. A second local maximum
lies near $r=0.97$, with $R^2=0.94726$ in the underlying scan. These peaks
describe the quality of fits to different relaxation experiments at
different $r$; they are not peaks of a magnetization probability
distribution at a single parameter set.}
\label{fig:highp_double}
\end{figure}

\begin{figure}[p]
\centering
{\small \textbf{(a)}\quad $p=0.92$, $\alpha=0$}
\par
\smallskip \includegraphics[width=14.85cm]{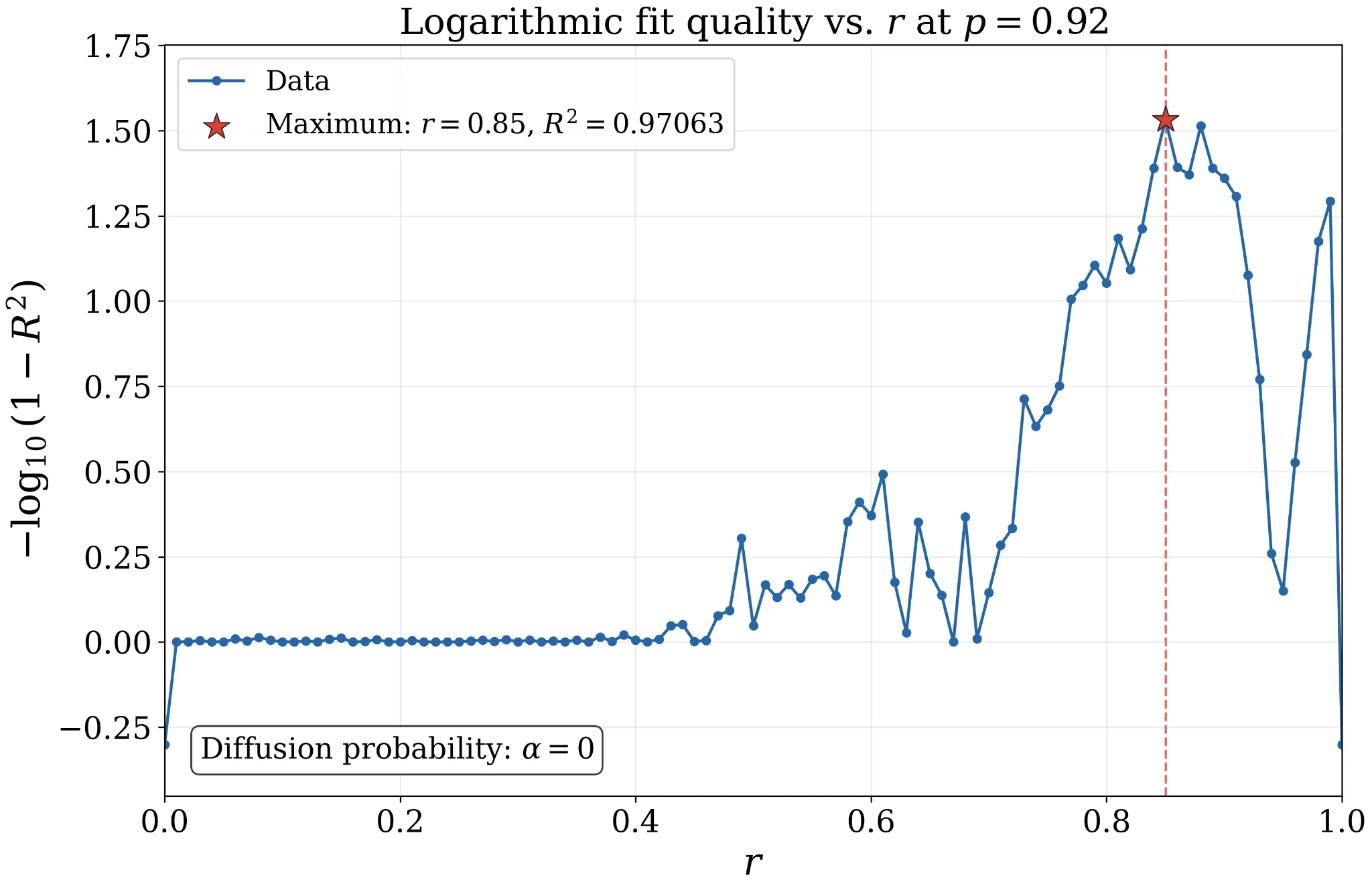}
\par
\smallskip {\small \textbf{(b)}\quad $p=0.94$, $\alpha=0$}
\par
\smallskip \includegraphics[width=14.85cm]{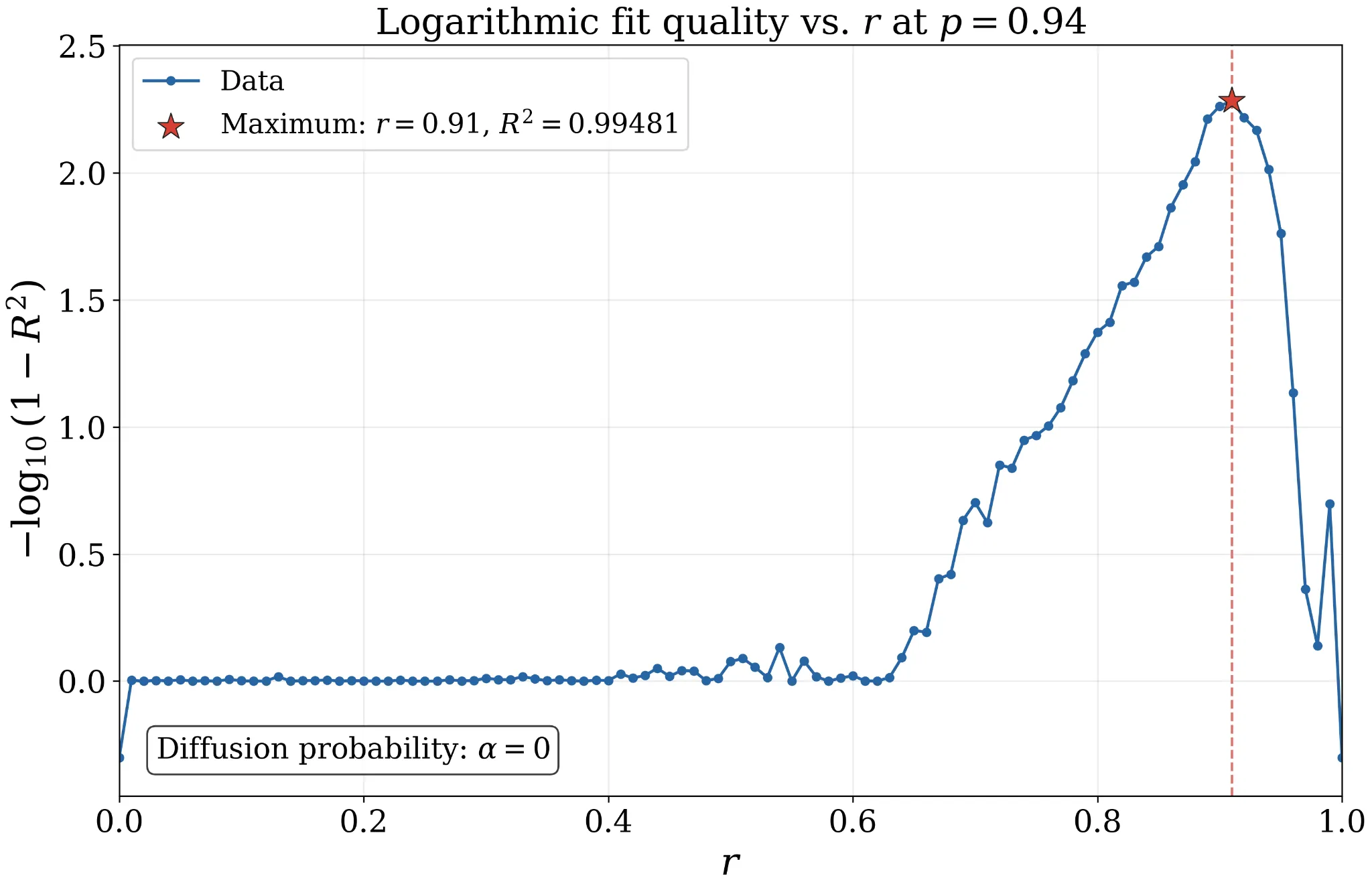}
\par
\smallskip
\caption{Profiles beyond $p=0.90$ at zero diffusion. (a) For $p=0.92$, the
selected maximum is at $r=0.85$ with $R^2=0.97063$; the high-$r$ structure
is broad and irregular. (b) For $p=0.94$, a more clearly dominant peak
occurs at $r=0.91$ with $R^2=0.99481$. The changing vertical scales should
be noted when comparing these panels with Figs.~\protect\ref%
{fig:highp_before} and \protect\ref{fig:highp_double}. Invalid-fit markers
have the same convention as before.}
\label{fig:highp_after}
\end{figure}

The profiles in Figs.~\ref{fig:highp_before}--\ref{fig:highp_after} resolve
the large-$p$ structure for $\alpha=0$. At $p=0.82$, the dominant peak is at 
$r=0.66$ and has $R^2=0.99898$. At $p=0.88$, the maximum moves to $r=0.69$
and decreases to $R^2=0.99199$, while an upturn develops at larger $r$ [Fig.~%
\ref{fig:highp_before}]. The central profile at $p=0.90$ is qualitatively
different: two separated regions have comparable peak heights [Fig.~\ref%
{fig:highp_double}]. The global maximum remains at $r=0.66$, with $%
R^2=0.94959$, while a second maximum occurs near $r=0.97$, with $R^2=0.94726$
in the underlying zero-diffusion scan. Their indices, about $1.297$ and $%
1.278$, are close. Both fits are appreciably poorer than the representative
optima in Fig.~\ref{fig:optimization}.

At $p=0.92$, the sampled global maximum lies at $r=0.85$, with $R^2=0.97063$%
, within a broad and irregular high-$r$ feature. At $p=0.94$, a more
prominent maximum is recovered at $r=0.91$, with $R^2=0.99481$ [Fig.~\ref%
{fig:highp_after}]. Thus, the sequence is not a uniform pair of peaks moving
smoothly with $p$. It shows the degradation of a lower-$r$ optimum,
competition between separated fit-quality regions, and the emergence of a
dominant higher-$r$ optimum. Table~\ref{tab:highp} summarizes the global
maxima. The observed change in dominance provides a possible explanation for
the abrupt displacement of the selected line in the heatmap, without
requiring a discontinuity in the thermodynamic phase boundary.

\begin{table}[htbp]
\centering
\begin{tabular}{cccc}
\hline
$p$ & $\widehat r_c(p,0)$ & $R^2_{\max}$ & $\mathcal{Q}_{\max}$ \\ \hline
0.82 & 0.66 & 0.99898 & 2.991 \\ 
0.88 & 0.69 & 0.99199 & 2.096 \\ 
0.90 & 0.66 & 0.94959 & 1.297 \\ 
0.92 & 0.85 & 0.97063 & 1.532 \\ 
0.94 & 0.91 & 0.99481 & 2.285 \\ \hline
\end{tabular}%
\caption{Global optimization maxima in the zero-diffusion profiles. LFQI
values are computed from the displayed coefficients and rounded to three
decimal places. These are sampled estimates without statistical error bars;
the secondary maximum at $p=0.90$ is discussed in the text.}
\label{tab:highp}
\end{table}

The competing peaks warrant further investigation, but do not distinguish a
multicritical point or a weak first-order transition from crossover or
finite-time effects. Multicriticality would require evidence that distinct
transition lines or ordering regimes meet, whereas a first-order transition
would require phase coexistence and a discontinuous order parameter in the
large-system limit. The two maxima of $\mathcal{Q}(r)$ correspond to
different parameter values, rather than coexisting phases at one parameter
value. Fit quality alone also does not test the decay exponent or its
stability under changes of the fitting window.

The exact density map also provides an analytical check on transient
relaxation under synchronous dynamics. For the initial condition $q_{0}=1$,
Eq.~\eqref{eq:mapaq} gives 
\begin{equation}
q_{t}-q^{\ast }=(1-p-r)^{t}\left[ 1-q^{\ast }\right] ,\qquad q^{\ast }=\frac{%
p}{p+r}.  \label{eq:densitytransient}
\end{equation}%
The following estimates are obtained by evaluating Eq.~%
\eqref{eq:densitytransient} for the auxiliary density introduced in the
analytical description. The optimization uses the magnetization $%
\left\langle m(t)\right\rangle $. When $p+r>1$, $q_{t}$ alternates around
its stationary value. At $(p,r)=(0.90,0.97)$, the multiplier is $-0.87$,
whose magnitude after 30 steps is about $0.015$; at $(0.90,0.66)$ it is $%
-0.56$, and the corresponding magnitude is about $2.8\times 10^{-8}$. These
numbers describe the relative remaining density transient, not the
magnetization residual or a demonstrated cause of the second peak. They
nevertheless motivate examining the even- and odd-time sequences separately
and shifting the lower fitting cutoff. Spatial and magnetic relaxation can
retain additional time scales even after the mean density has relaxed.

A more detailed analysis should inspect $\left\langle m(t)\right\rangle $,
local logarithmic slopes, and fit residuals for both peak regions and the
intervening minimum. Repeating the optimization for later windows and
resampling complete independent runs would test the stability of both peaks
while retaining temporal correlations within trajectories. Simulations at
additional lattice sizes, together with stationary magnetization
distributions, Binder cumulants, and relaxation from different initial
states, would then address the order of the transition. Finite-size
histogram methods provide a useful methodological precedent for
distinguishing weak first-order behavior~\cite{Lee1990}, although their
equilibrium free-energy interpretation cannot simply be transferred to this
irreversible model. In an up--down symmetric system, peaks at opposite
magnetizations alone also reflect the two symmetry-related ordered states
and do not establish coexistence between ordered and disordered phases.

\section{Conclusions}

\label{sec:conclusions}

We used nonequilibrium Monte Carlo relaxation to estimate the
diffusion-dependent phase diagram of the three-state immune-system
automaton. At fixed $p$, maximizing the coefficient of determination selects
the value of $r$ whose magnetization most closely follows a power law over $%
30\leq t\leq150$. The logarithmic fit-quality index displays differences
between nearly perfect fits while preserving this selection criterion.

Diffusion changes the region of high fit quality in the $(p,r)$ plane and
therefore the white curve that traces its maxima at fixed $p$. Along the
regular portion of the diagram, increasing diffusion shifts the estimated
critical line towards larger replacement probabilities, consistent
with polarization persisting under stronger replacement. The single-site
calculation gives $r_c^{\mathrm{MF}}=1.3341574471p$, while the published
pair approximation and Monte Carlo line provide nondiffusive benchmarks. The
absence of a diffusion dependence in homogeneous mean field reflects the
removal of spatial correlations, through which exchanges affect subsequent
reaction updates.

At zero diffusion, competing fit-quality maxima near $p=0.9$ and the marked
reduction in the best $R^2$ identify a region requiring closer dynamical
analysis. These observations do not establish multicriticality or a weak
first-order transition. Tests of the relaxation curves, fitting windows, and
size dependence are needed to resolve the competing regimes.

Mobility-dependent phase diagrams have also been found in epidemic~\cite%
{Silva2015} and surface-reaction models~\cite{Fernandes2026}. Here,
transient relaxation both estimates the shift of the transition and
identifies features that deserve comparison with stationary-state behavior.
These results provide a basis for examining how additional local processes
influence collective polarization in minimal models of T-helper-cell
dynamics.

\section*{Declarations}

\noindent \textbf{Funding:} RDS acknowledges financial support from the Brazilian agency CNPq (Conselho Nacional de Desenvolvimento Científico e Tecnológico) under Grants 304575/2022-4 and 309560/2025-0. RDS also thanks FAPERGS (Fundação de Amparo à Pesquisa do Estado do Rio Grande do Sul) for financial support under Grant 25/2551-0002529-0.

\singlespacing

\noindent \textbf{Data availability:} All data used in this work are available from the corresponding author upon reasonable request via email: rdasilva@if.ufrgs.br.

\singlespacing

\noindent \textbf{Conflicts of interest / Competing interests:} The authors declare no competing financial interests or conflicts of interest.

\singlespacing

\noindent \textbf{Author contributions:} All authors contributed equally to the conceptualization, methodology, formal analysis, writing, and revision of this manuscript.

\bibliographystyle{unsrt}
\bibliography{references_diffusion}

\end{document}